\documentclass[11pt,a4paper]{article}
\usepackage[hmargin=25mm,vmargin=22mm]{geometry}
\usepackage[T1]{fontenc}
\usepackage{lmodern}
\usepackage{amsmath,amssymb,bm}
\usepackage{booktabs,tabularx,array}
\usepackage[round,authoryear]{natbib}
\usepackage{tikz,pgfplots}
\usetikzlibrary{arrows.meta,patterns}
\pgfplotsset{compat=1.18}
\usepackage[hidelinks]{hyperref}

\newcommand{\E}{\mathbf E}
\newcommand{\B}{\mathbf B}
\newcommand{\F}{\mathbf F}
\newcommand{\ez}{\mathbf e_z}
\newcommand{\ex}{\mathbf e_x}
\newcommand{\ey}{\mathbf e_y}
\newcommand{\dd}{\mathrm d}
\newcommand{\sgn}{\operatorname{sgn}}

\definecolor{pointcol}{RGB}{90,90,90}
\definecolor{finitecol}{RGB}{30,83,133}
\pgfplotsset{forceaxis/.style={width=.48\textwidth,height=4.8cm,axis lines=left,axis line style={gray},tick label style={font=\footnotesize},label style={font=\small},title style={font=\small},samples=201,domain=-2:2,legend style={draw=none,fill=none,font=\scriptsize},unbounded coords=jump}}
\title{Determinism, Indeterminism, and the Point-Particle Idealization: From Norton's Dome to Electromagnetism}
\author{Oliver Passon\\\small School of Mathematics and Natural Sciences\\\small University of Wuppertal, Germany\\\small \texttt{passon@uni-wuppertal.de}}
\date{}

\begin{document}
\maketitle
\begin{abstract}
The debate about Norton's dome has largely concerned the physical significance of the idealizations employed in its construction. Chen and Kuo have recently shown that replacing the point particle with a rigid sphere of positive radius excludes spontaneous departure from rest. We investigate corresponding modifications of two electrostatic and two magnetostatic examples of Lipschitz indeterminism. In all four cases, uniqueness can be restored by introducing finite spatial extent without changing the prescribed external fields. We identify sufficient conditions for this regularization and investigate its limitations. In particular, the same finite current loop can exhibit deterministic or indeterministic motion depending on the external field in which it is placed. In this respect, the geometrical regularization of Norton's dome is more robust. Furthermore, every delayed-departure solution of the aligned point magnetic dipole can be recovered as a limit of deterministic finite-loop solutions with suitably chosen vanishing perturbations of the initial data. These results illustrate that the significance of an idealization for determinism depends on the physical interaction in which it enters, and that determinism need not be preserved by the idealizing limits that relate different classical descriptions.
\end{abstract}

\section{Introduction}

Norton's dome provides a particularly simple illustration of the failure of determinism in classical mechanics \citep{Norton2003,Norton2008}. A particle at rest at the apex of a suitably shaped frictionless dome may remain there indefinitely or begin to move at an arbitrary later instant. 

The possibility of indeterminism in classical mechanics was, of course, already well known: examples in the modern literature include the non-collision singularities in Newtonian gravitational systems established by \citet{Xia1992} and the mechanical supertask constructed by \citet{Laraudogoitia1996}. However, these examples involve rather intricate dynamical configurations or infinitely many particles, while Norton's dome has all the appearance of an elementary textbook problem in mechanics.\footnote{For nineteenth-century anticipations of Norton's construction, notably by Boussinesq, see \citet{VanStrien2014}.}

It is precisely this apparent simplicity that invites closer scrutiny of the seemingly innocent idealizations employed in the construction. Much of the ensuing debate has concerned their physical significance \citep{Malament2008,Wilson2009,Fletcher2012}. Norton himself discusses the discontinuous change in determinacy when the curvature of the dome becomes infinite \citep[pp.~794--796]{Norton2008}. \citet{Korolev2007b} investigates the consequences of relaxing idealizations concerning elasticity in several Norton-type systems, while \citet{Fletcher2019} shows that the failure of determinism survives under suitable conditions when the inertial-frame approximation is relaxed.

A recent investigation by \citet{ChenKuo2026} addresses another idealization of Norton's construction: the treatment of the moving body as a point particle. Replacing it with a rigid sphere of any positive radius changes the geometry of the center-of-mass motion and excludes spontaneous departure from rest. Under suitable geometric and energetic conditions, the authors extend this result to more general bodies (see Sec.~\ref{sec:point}).

Lipschitz indeterminism, however, is not confined to purely mechanical systems. \citet{Fletcher2012} constructed two electrostatic counterparts of Norton's dome, involving a point charge and a point electric dipole. In a recent companion paper \citep{Passon2026}, we extended the family to magnetostatics, considering a moving point charge and a point magnetic dipole. There is thus a certain irony in the present investigation: having just extended the range of physical examples exhibiting Lipschitz indeterminism, we now ask whether introducing finite spatial extent removes indeterminism from these very examples.

We show that uniqueness can indeed be restored in suitable finite-size realizations of all four electromagnetic models (see Secs.~\ref{sec:electric} and \ref{sec:magnetic}).  Fletcher already noted this possibility for his electric-dipole example (footnote~21 in the preprint version of \citealp{Fletcher2012}). What makes the systematic comparison interesting is that the restoration of determinism proceeds through physically distinct mechanisms. In the case of Norton's dome, finite size modifies the geometry of the center-of-mass motion through the contact interaction, whereas in the electromagnetic cases, it modifies the effective force law without changing the prescribed field.

But how robust is this restoration of determinism? Can an extended body whose motion has been regularized in this way exhibit indeterminism in a different physical setting? By combining two of our magnetic examples, we show in Sec.~\ref{sec:general} that this is indeed possible: the very same current loop whose dynamics have been regularized in one magnetic field exhibits Lipschitz indeterminism in another. This reveals an interesting difference between the geometrical and electromagnetic regularizations.

Finally, the magnetic-dipole example allows us to investigate the relationship between deterministic finite-body models and their indeterministic point-body limit. We show in Sec.~\ref{sec:limit} that the non-unique trajectories of the point-dipole model can all be recovered as limits of deterministic finite-body trajectories with suitably chosen initial conditions. 
\section{The point models and finite-size regularization}\label{sec:point}
Norton's dome has been climbed often enough in the philosophical literature, and we shall not retrace the entire route here. Readers unfamiliar with the debate are referred to \citet{Norton2008}, \citet{Wilson2009}, and \citet{Fletcher2012}. We focus instead on the mathematical core of Chen and Kuo's finite-size regularization and on the conceptual contrast with its electromagnetic counterparts.

\subsection{Norton's dome and geometrical regularization}
Norton's dome provides the normal form for the examples considered here. A point particle constrained to move frictionlessly on the dome satisfies
\begin{equation}\label{eq:norton}
 \ddot r=b\sqrt r,\qquad r(0)=\dot r(0)=0,\qquad b>0,
\end{equation}
where $r$ is the arc length from the apex. Besides the stationary solution, the equation admits the delayed-departure solutions $r_T(t)=b^2(t-T)^4/144$ for $t>T$, joined to rest for $t\leq T$, with arbitrary $T\geq0$. The gravitational height loss is $h(r)=2br^{3/2}/(3g)$, where $g$ is the gravitational acceleration.

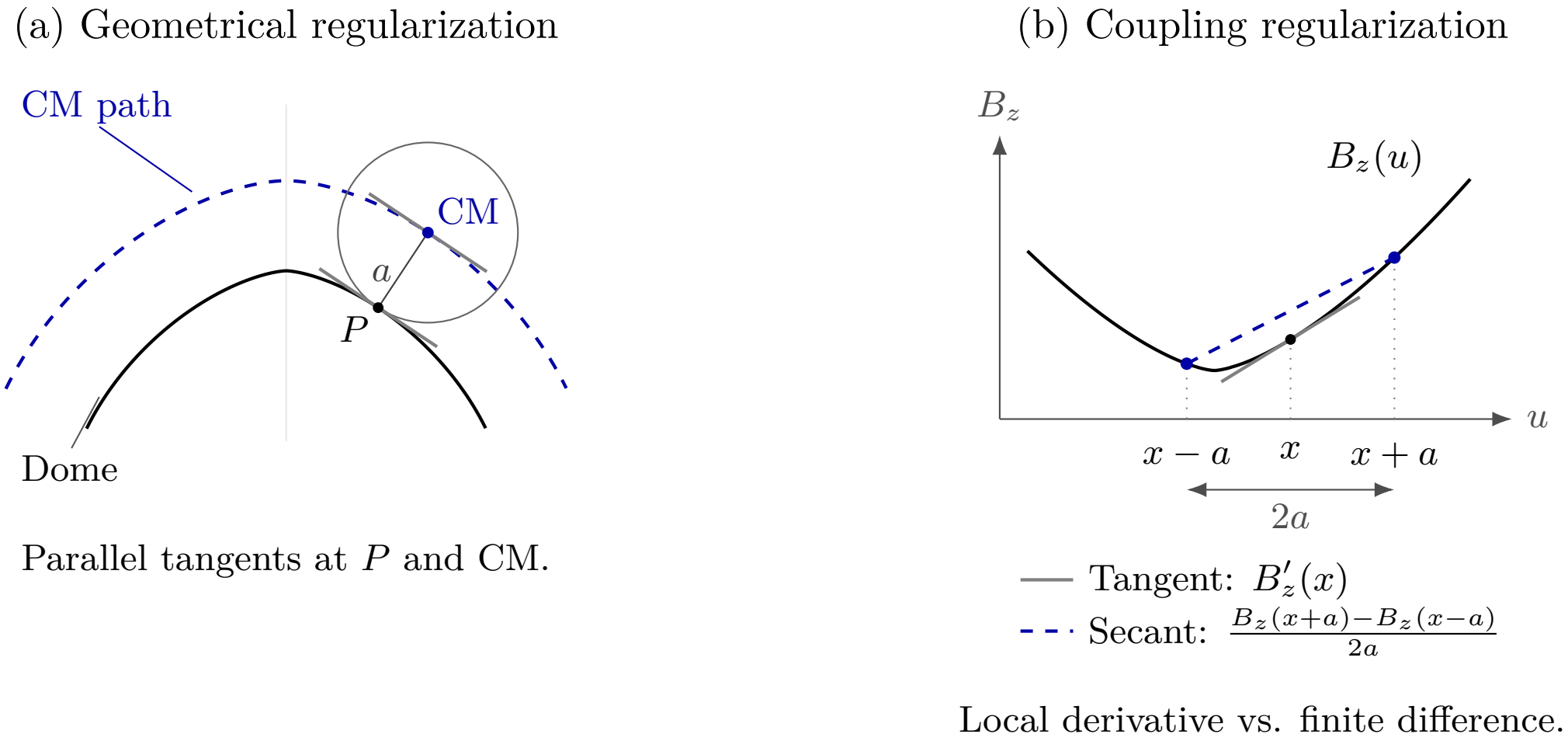
\begin{figure}[htbp]
\centering
\begin{minipage}[t]{.48\linewidth}
\centering\small (a) Geometrical regularization\par\medskip
\begin{tikzpicture}[x=1.18cm,y=1.18cm,>=Latex,font=\footnotesize]
\def\k{.65}\def\rad{.65}\def\tp{.85}
\pgfmathsetmacro{\px}{2/(3*\k^2)*(1-(1-\k^2*\tp^2)^1.5)}
\pgfmathsetmacro{\py}{-2*\k/3*\tp^3}
\pgfmathsetmacro{\sn}{\k*\tp}
\pgfmathsetmacro{\cs}{sqrt(1-\sn^2)}
\pgfmathsetmacro{\cx}{\px+\rad*\sn}
\pgfmathsetmacro{\cy}{\py+\rad*\cs}
\coordinate (P) at (\px,\py);
\coordinate (CM) at (\cx,\cy);
\draw[gray!18,line width=.4pt] (0,-1.23)--(0,1.20);
\draw[thick,black,domain=-1.38:1.38,samples=161,variable=\t]
 plot ({sign(\t)*2/(3*\k^2)*(1-(1-\k^2*(\t)^2)^1.5)}, {-2*\k/3*abs(\t)^3});
\draw[blue!65!black,thick,dashed,domain=-1.38:1.38,samples=161,variable=\t]
 plot ({sign(\t)*2/(3*\k^2)*(1-(1-\k^2*(\t)^2)^1.5)+\rad*\k*\t}, {-2*\k/3*abs(\t)^3+\rad*sqrt(1-\k^2*(\t)^2)});
\draw[black!60] (CM) circle[radius=\rad];
\draw[gray,thick] ({\px-.51*\cs},{\py+.51*\sn})--({\px+.51*\cs},{\py-.51*\sn});
\draw[gray,thick] ({\cx-.51*\cs},{\cy+.51*\sn})--({\cx+.51*\cs},{\cy-.51*\sn});
\draw[black!75] (P)--(CM) node[pos=.46,left,inner sep=2pt] {$a$};
\fill (P) circle (1.3pt) node[below left,inner sep=2pt] {$P$};
\fill[blue!65!black] (CM) circle (1.4pt) node[above right,inner sep=2pt] {CM};
\node[anchor=west] at (-2.02,-1.45) {\strut Dome};
\draw[black!65,thin] (-1.55,-1.28)--(-1.35,-.91);
\node[anchor=west,text=blue!65!black] at (-2.02,1.18) {CM path};
\draw[blue!65!black,thin] (-1.35,1.04)--(-.68,.57);
\end{tikzpicture}\par\smallskip
{\footnotesize Parallel tangents at $P$ and CM.}
\end{minipage}\hfill
\begin{minipage}[t]{.48\linewidth}
\centering\small (b) Coupling regularization\par\medskip
\begin{tikzpicture}[x=1.18cm,y=1.18cm,>=Latex,font=\footnotesize]
\def\xc{.55}\def\hw{.75}
\pgfmathsetmacro{\xl}{\xc-\hw}\pgfmathsetmacro{\xr}{\xc+\hw}
\pgfmathsetmacro{\yl}{.35+.55*abs(\xl)^1.5}
\pgfmathsetmacro{\yr}{.35+.55*abs(\xr)^1.5}
\pgfmathsetmacro{\yc}{.35+.55*abs(\xc)^1.5}
\pgfmathsetmacro{\sl}{.825*sqrt(\xc)}
\draw[->,black!70] (-1.55,0)--(2.15,0) node[right] {$u$};
\draw[->,black!70] (-1.55,0)--(-1.55,2.05) node[above] {$B_z$};
\draw[thick,black,domain=-1.35:1.85,samples=161,variable=\t] plot (\t,{.35+.55*abs(\t)^1.5});
\draw[gray,dotted] (\xl,0)--(\xl,\yl) (\xr,0)--(\xr,\yr) (\xc,0)--(\xc,\yc);
\draw[blue!65!black,thick,dashed] (\xl,\yl)--(\xr,\yr);
\draw[gray,thick] ({\xc-.5},{\yc-.5*\sl})--({\xc+.5},{\yc+.5*\sl});
\fill[blue!65!black] (\xl,\yl) circle (1.5pt) (\xr,\yr) circle (1.5pt);
\fill (\xc,\yc) circle (1.3pt);
\node[below=2pt] at (\xl,0) {$x-a$};
\node[below=2pt] at (\xc,0) {$x$};
\node[below=2pt] at (\xr,0) {$x+a$};
\node[anchor=west] at (.7,1.88) {$B_z(u)$};
\draw[<->,black!70] (\xl,-.51)--(\xr,-.51) node[midway,below] {$2a$};
\draw[gray,thick] (-1.4,-1.16)--(-1.02,-1.16) node[right,black] {Tangent: $B_z'(x)$};
\draw[blue!65!black,thick,dashed] (-1.4,-1.53)--(-1.02,-1.53) node[right,black] {Secant: $\frac{B_z(x+a)-B_z(x-a)}{2a}$};
\end{tikzpicture}\par\smallskip
{\footnotesize Local derivative vs. finite difference.}
\end{minipage}
\caption{Two mechanisms of finite-size regularization. (a) The center of a sphere on Norton's dome follows a normal offset of the supporting profile. The tangents at corresponding points are parallel, but the center-of-mass curve has bounded curvature. (b) A finite magnetic loop samples the same prescribed field at two separated positions: the derivative coupling of the point dipole is replaced by a finite difference. The profiles are plotted in illustrative dimensionless units.}
\label{fig:geom-vs-em-reg}
\end{figure}

\citet{ChenKuo2026} investigate what happens when the point particle is replaced by a rigid sphere of radius $a>0$ with a spherically symmetric mass distribution. The key observation is that the dynamics of the center-of-mass are better behaved than those of the original point particle: spontaneous departure from rest is no longer possible. At first sight, this may seem somewhat counter-intuitive. After all, the center-of-mass follows a normal offset curve of the original dome profile at a distance equal to the sphere radius (Fig.~\ref{fig:geom-vs-em-reg}a). The tangents at corresponding points are parallel, so even the tangential component of gravity remains unchanged. What makes the difference is the curvature of the two trajectories. Just as in the case of two concentric circles, the local radii of curvature differ by the sphere radius:
\begin{equation}
    R_{\rm cm}=R_{\rm dome}+a.\label{eq:radii}
\end{equation}
Whereas the radius of curvature of Norton's dome tends to zero at the apex, that of the center-of-mass trajectory tends to $a$. The curvature singularity is thus removed without modifying the supporting surface itself.

In the frictionless, non-spinning sphere model, the tangential acceleration is still given by $g\sin\theta$, where $\theta$ denotes the local inclination.  However, owing to the bounded curvature of the center-of-mass trajectory, the inclination now varies at a bounded rate with the arc length $s$, measured along this trajectory from the initial position above the apex. In particular, near the apex, the equation of motion becomes
\begin{equation}
    \ddot s \sim \frac{g}{a}s,
\end{equation}
rather than the square-root dependence of the point-particle model. The bounded curvature ensures that the resulting acceleration is locally Lipschitz, and spontaneous departure from rest is excluded. Equivalently, the gravitational height loss is now quadratic in the displacement, $h_a(s)\sim s^2/(2a)$, rather than proportional to $r^{3/2}$.

\citet{ChenKuo2026} extend their result to more general bodies under suitable geometric and energetic conditions. Positive volume alone, however, does not guarantee that these conditions are satisfied, as illustrated by bodies with sharp contact tips or deformable bodies capable of releasing internal energy. Whether uniqueness fails in such cases requires a separate investigation.

The essential feature of this geometrical regularization is that finite spatial extent changes the accessible positions of the center-of-mass. Can finite spatial extent also restore determinism in systems governed by explicit force laws rather than geometrical constraints?
   
\subsection{The electromagnetic counterparts}
The occurrence of Lipschitz indeterminism in classical physics is not restricted to mechanical systems involving geometrical constraints. \citet{Fletcher2012} extended the phenomenon to electrostatics, and \citet{Passon2026} subsequently demonstrated its occurrence in magnetostatics. Two types of coupling are of particular interest. Since the force on a point charge involves the electromagnetic field itself, a suitable non-Lipschitz field can give rise to non-unique evolution. In the case of a point dipole, however, the force involves spatial derivatives of the field. Thus, even a continuously differentiable field can give rise to Lipschitz indeterminism.

How does finite spatial extent affect these two types of coupling? In contrast to the geometrical regularization discussed above, neither the prescribed field nor the accessible positions of the center-of-mass are changed. Instead, the interaction involves contributions from different spatial positions. For distributed charges, this amounts to spatial averaging of the field; for dipoles of finite spatial extent, the derivative coupling is replaced by a finite difference, which itself admits an interpretation in terms of spatial averaging; compare Fig.~\ref{fig:geom-vs-em-reg}b.

Table~\ref{tab:point} summarizes the four models. For details of their construction, including the specification of the sources and the derivation of the non-unique solutions, we refer to the original papers. In the following, we retain the prescribed external fields but replace the point-like test bodies with suitable bodies of finite spatial extent. As in the original models, sources and test bodies are allowed to interpenetrate, and back-reaction is neglected. In all cases, the mass distribution is assumed to be symmetric about the geometric center of the test body, which thus coincides with its center-of-mass.
\begin{table}[htbp]
\centering\small
\begin{tabularx}{\textwidth}{@{}l X X@{}}
\toprule
Test body & External field near the relevant region & Initial motion and coupling\\
\midrule
Electric charge & $\E=A r^{1/2}\hat{\mathbf r}$ & Rest at origin; $q\E$\\
Electric dipole & $\E=D r^{3/2}\hat{\mathbf r}$ & Rest at origin; $\nabla(\mathbf p\cdot\E)$\\
Charge in magnetic field & $\B=-B_*\sqrt{y_+}\,\ez$ & Motion along $x$-axis; $q\mathbf v\times\B$\\
Magnetic dipole & $\B=(B_c+2C|x|^{3/2}/(3\mu_d))\ez$ & Rest, aligned; $\nabla(\bm\mu\cdot\B)$\\
\bottomrule
\end{tabularx}
\caption{The electromagnetic point-body models. $A$, $D$, $B_*$, and $C$ are positive constants with the appropriate dimensions, $B_c>0$, $r=|\mathbf r|$, $\hat{\mathbf r}=\mathbf r/r$ for $r>0$, and $y_+=\max(y,0)$. All fields are prescribed external fields. \label{tab:point}} 
\end{table}
 
\section{Finite electric bodies}\label{sec:electric}
We begin with the two electrostatic constructions of \citet{Fletcher2012}, replacing the point charge with a uniformly charged sphere and the point-like electric dipole with a rigid pair of charges at finite separation.

\subsection{A uniformly charged sphere\label{ssec:unicharged}}

Consider first the electrostatic example with the radially symmetric field $\E(\mathbf r)=A|\mathbf r|^{-1/2}\mathbf r$ and $\E(0)=0$, where $r=|\mathbf r|$ denotes the distance from the origin. A point charge $q>0$ of mass $m$, initially at rest at the origin, may depart along any radial direction since $m\ddot r=qA\sqrt r$. We replace the point charge with a rigid sphere of radius $a>0$, carrying a total charge $q$ uniformly throughout its volume. The sphere is treated as a test body; its self-forces, deformation, and back-reaction on the external sources are neglected.  Denoting the position of its center-of-mass by $\mathbf r_{\rm cm}$ and the position of a charge element relative to the center by $\mathbf s$, the exact external force is
\begin{equation}\label{eq:sphere}
 \F_a(\mathbf r_{\rm cm})=
 \frac{q}{V_a}\int_{|\mathbf s|\leq a}
 \E(\mathbf r_{\rm cm}+\mathbf s)\,\dd^3s,
 \qquad V_a=\frac{4\pi a^3}{3}.
\end{equation}
The net torque about the center vanishes by spherical symmetry. In particular, an initially non-rotating sphere remains non-rotating.

To understand the regularizing effect of spatial averaging, consider a small displacement of the sphere. Since the integration volumes before and after the displacement largely overlap, only the contributions at the boundary matter. This gives
\begin{equation}
 \frac{\partial F_{a,i}}{\partial r_{{\rm cm},j}}
 =\frac{q}{V_a}\int_{|\mathbf s|=a}
 E_i(\mathbf r_{\rm cm}+\mathbf s)n_j\,\dd S,
\end{equation}
where $i$ and $j$ denote Cartesian components and $\mathbf n=\mathbf s/a$ is the outward unit normal.  Since the electric field is continuous, so is this surface integral. The averaged force is, therefore, continuously differentiable despite the singular field gradient.

At $\mathbf r_{\rm cm}=0$, the net force vanishes due to symmetry, and the surface integral evaluates to
\begin{equation}
 \left.\frac{\partial F_{a,i}}{\partial r_{{\rm cm},j}}
 \right|_{\mathbf r_{\rm cm}=0}
 =\frac{qA}{\sqrt a}\delta_{ij}.
\end{equation}
Consequently,
\begin{equation}\label{eq:spherelinear}
 \F_a(\mathbf r_{\rm cm})=
 \frac{qA}{\sqrt a}\mathbf r_{\rm cm}
 +o(|\mathbf r_{\rm cm}|).
\end{equation}
For each positive radius, the sphere initially at rest at the origin must remain at rest. The equilibrium is unstable, but the effective force is linear to leading order. Equivalently, the potential-energy loss is quadratic in the displacement, in direct mathematical analogy with the rigid sphere on Norton's dome. Here, however, this behavior arises from spatial averaging of the electric field rather than from contact geometry.
 
\subsection{An electric dipole of finite separation\label{ssec:edipol}}
Fletcher's second example is based on the continuously differentiable radial field $\E(\mathbf r)=D|\mathbf r|^{1/2}\mathbf r$, with $D>0$. For a point electric dipole aligned along the $x$-axis, $\mathbf p=p\ex$, the axial force is
\begin{equation}\label{eq:edipolepoint}
 F_0(x)=p\frac{\dd E_x}{\dd x}=\frac{3Dp}{2}\sqrt{|x|}.
\end{equation}
Rest and delayed departure in the positive $x$-direction are both possible.\footnote{The coefficient here follows from the longitudinal derivative of the radial field; the accessible preprint of Fletcher's paper gives a different numerical coefficient, which is irrelevant to the non-uniqueness.}

As Fletcher's remark suggests, a rigid pair of charges $\pm Q$ separated by $2a$ couples to field values rather than to their derivatives. Holding $p=2aQ$ fixed and denoting the axial position of the midpoint of the dipole by $x$, its exact axial force is
\begin{equation}\label{eq:edipolefinite}
 F_a(x)=\frac{Dp}{2a}\left[\sgn(x+a)|x+a|^{3/2}-\sgn(x-a)|x-a|^{3/2}\right].
\end{equation}
The torque vanishes in the aligned configuration, so the motion remains axial. Since the electric field itself has continuous first derivatives, both the force and the torque now vary smoothly with the position and orientation of the dipole. The singularity responsible for the non-uniqueness of the point-dipole motion no longer enters the equations of motion. At any positive separation, the motion is therefore uniquely determined. 

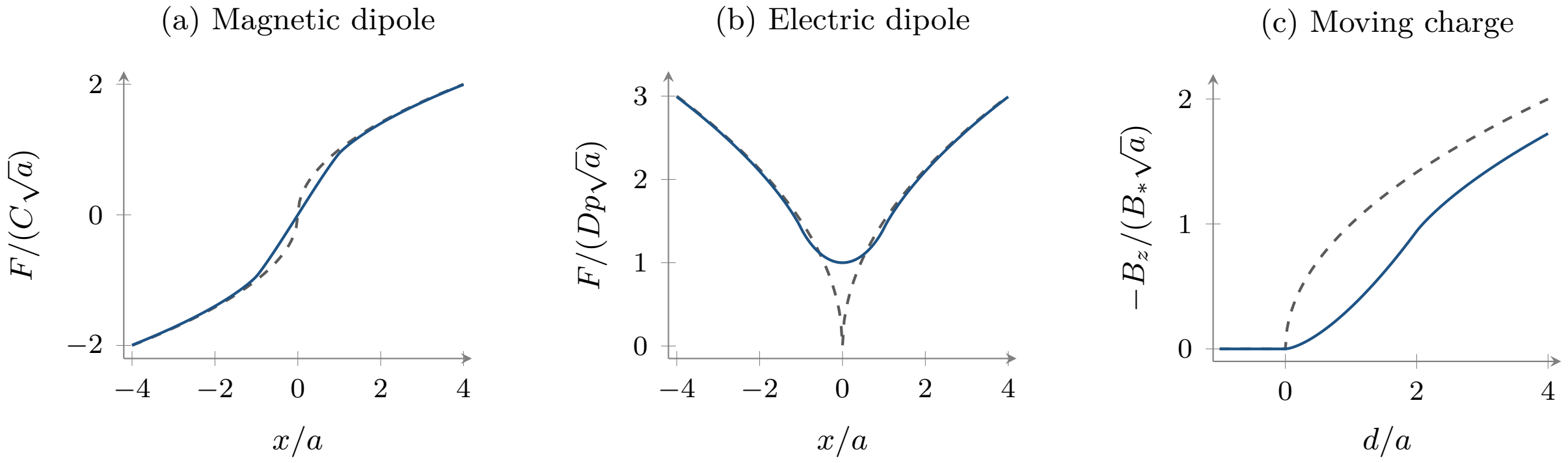
\begin{figure}[!htbp]
\centering
\pgfplotsset{
 compactaxis/.style={
 forceaxis,
 width=.32\textwidth,
 height=4.5cm,
 tick label style={font=\scriptsize},
 label style={font=\footnotesize},
 title style={font=\footnotesize},
 samples=201
 }}
\begin{tikzpicture}
\begin{axis}[
 compactaxis,
 title={(a) Magnetic dipole},
 xlabel={$x/a$},
 ylabel={$F/(C\sqrt a)$},
 domain=-4:4,
 xmin=-4.2,xmax=4.2,
 ymin=-2.2,ymax=2.2,
 xtick={-4,-2,0,2,4},
 ytick={-2,0,2}]
\addplot[pointcol,dashed,thick]
 {sign(x)*sqrt(abs(x))};
\addplot[finitecol,thick]
 {(abs(x+1)^1.5-abs(x-1)^1.5)/3};
\end{axis}
\end{tikzpicture}\hfill
\begin{tikzpicture}
\begin{axis}[
 compactaxis,
 title={(b) Electric dipole},
 xlabel={$x/a$},
 ylabel={$F/(Dp\sqrt a)$},
 domain=-4:4,
 xmin=-4.2,xmax=4.2,
 ymin=-.15,ymax=3.3,
 xtick={-4,-2,0,2,4},
 ytick={0,1,2,3}]
\addplot[pointcol,dashed,thick]
 {1.5*sqrt(abs(x))};
\addplot[finitecol,thick]
 {(sign(x+1)*abs(x+1)^1.5
 -sign(x-1)*abs(x-1)^1.5)/2};
\end{axis}
\end{tikzpicture}\hfill
\begin{tikzpicture}
\begin{axis}[
 compactaxis,
 title={(c) Moving charge},
 xlabel={$d/a$},
ylabel={$-B_z/(B_*\sqrt a)$},
domain=-1:4,
 xmin=-1.1,xmax=4.2,
 ymin=-.1,ymax=2.2,
 xtick={0,2,4},
 ytick={0,1,2}]
\addplot[pointcol,dashed,thick]
 {sqrt(max(x,0))};
\addplot[finitecol,thick]
 {(max(x,0)^1.5-max(x-2,0)^1.5)/3};
\end{axis}
\end{tikzpicture}
\caption{Dashed grey: point-body models; solid blue: finite-size models. All quantities are plotted in dimensionless units. (a) Magnetic dipole: comparison of $F_0(x)=C\,\mathrm{sgn}(x)\sqrt{|x|}$ with the finite-loop force of Eq.~\eqref{eq:loop}. Spatial averaging of the odd force profile preserves the equilibrium but produces a linear force near the origin. (b) Electric dipole: comparison of $F_0(x)=(3Dp/2)\sqrt{|x|}$ with the finite-dipole force of Eq.~\eqref{eq:edipolefinite}. Averaging the even, non-negative force removes the equilibrium altogether. (c) Moving charge: comparison of the original magnetic field with the field averaged over the extended charge distribution of Eq.~\eqref{eq:magcharged}. The gradual penetration of the charge distribution into the field region changes the onset from a square-root dependence to a $d^{3/2}$ dependence. Unlike in (a) and (b), the plotted quantity describes the magnetic field rather than the force itself, since the latter also depends on the velocity of the body.}
\label{fig:forces}
\end{figure}

Note, however, that the equilibrium of the point dipole is not preserved. With the center of the finite dipole at the origin, the positive charge is repelled from the origin while the negative charge is attracted towards it. The two forces thus reinforce rather than cancel each other, yielding $F_a(0)=Dp\sqrt a>0$. The finite dipole necessarily departs from rest. In contrast to the finite sphere on Norton's dome, the restoration of determinism does not entail the persistence of rest. This rather striking consequence of spatial averaging is illustrated in Fig.~\ref{fig:forces}b: the minimum of the force profile is lifted away from zero.

\section{Finite bodies in magnetic fields\label{sec:magnetic}}

The two magnetostatic examples introduced in \citet{Passon2026} illustrate rather different manifestations of Lipschitz indeterminism. Whereas the point-like magnetic dipole exhibits a spontaneous departure from rest, just as the particle on Norton's dome does, the moving point charge can spontaneously change its trajectory without changing its kinetic energy. We investigate whether finite spatial extent restores uniqueness in both cases, replacing the point dipole with a current loop and the point charge with a spatially distributed charge.

\subsection{A finite current loop\label{ssec:finloop}}

For the magnetic dipole, consider the field
\begin{equation}
 \B(x)=\left(B_c+\frac{2C}{3\mu_d}|x|^{3/2}\right)\mathbf{e}_z.
\end{equation}
For a point magnetic dipole with moment $\boldsymbol{\mu}=\mu_d\mathbf{e}_z$ and mass $M$, the axial equation of motion is $M\ddot{x}=C\,\mathrm{sgn}(x)\sqrt{|x|}$, admitting delayed-departure solutions in either direction from exact rest at the origin.

As in the electric-dipole example, we can avoid the coupling to a field derivative by considering a dipole of finite spatial extent. A particularly simple realization is a neutral, rigid rectangular current loop in the $xy$-plane, with sides of lengths $2a$ and $L$ and a prescribed current $I$ in the positive sense about $\mathbf{e}_z$. Its magnetic moment is $\mu_d=2aLI$. To obtain a point-body limit in all spatial directions, one may take $L$ proportional to $a$ and vary $I$ so that $\mu_d$ remains fixed.

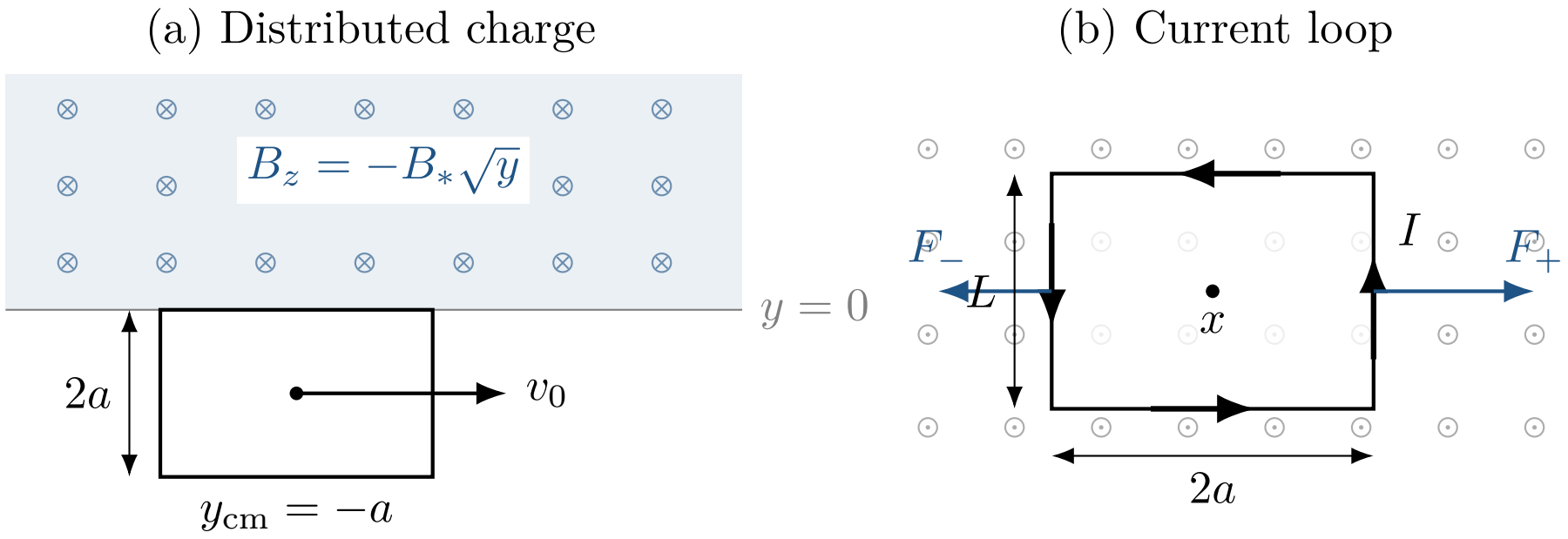
\begin{figure}[!htbp]
\centering
\begin{tikzpicture}[>=Latex,scale=.94,font=\small]
\begin{scope}
\fill[finitecol!9] (-.15,0) rectangle (5.8,1.9);
\draw[gray] (-.15,0)--(5.8,0) node[right] {$y=0$};
\foreach \x in {0.35,1.15,1.95,2.75,3.55,4.35,5.15}{
 \foreach \y in {.38,1.0,1.62}{\draw[finitecol!65] (\x,\y) circle (.075);\draw[finitecol!65] (\x-.048,\y-.048)--(\x+.048,\y+.048) (\x-.048,\y+.048)--(\x+.048,\y-.048);}}
\draw[thick,fill=white] (1.1,-1.35) rectangle (3.3,0);
\fill (2.2,-.675) circle (.055);
\draw[->,thick] (2.2,-.675)--(3.9,-.675) node[right] {$v_0$};
\draw[<->] (.85,-1.35)--(.85,0) node[midway,left] {$2a$};
\node[below] at (2.2,-1.35) {$y_{\rm cm}=-a$};
\node[above] at (2.8,1.92) {(a) Distributed charge};
\node[finitecol,fill=white,inner sep=2pt] at (2.9,1.13) {$B_z=-B_*\sqrt y$};
\end{scope}
\begin{scope}[xshift=7.2cm]
\foreach \x in {0.1,.8,1.5,2.2,2.9,3.6,4.3,5.0}{
 \foreach \y in {-.95,-.2,.55,1.3}{\draw[gray!65] (\x,\y) circle (.075);\fill[gray!65] (\x,\y) circle (.018);}}
\draw[thick,fill=white,fill opacity=.8] (1.1,-.8) rectangle (3.7,1.1);
\draw[->,very thick] (3.7,-.4)--(3.7,.45);
\draw[->,very thick] (1.1,.7)--(1.1,-.15);
\draw[->,very thick] (2.95,1.1)--(2.1,1.1);
\draw[->,very thick] (1.9,-.8)--(2.75,-.8);
\node[right] at (3.75,.65) {$I$};
\draw[->,thick,finitecol] (1.1,.15)--(.18,.15) node[above] {$F_-$};
\draw[->,thick,finitecol] (3.7,.15)--(5.0,.15) node[above] {$F_+$};
\draw[<->] (1.1,-1.18)--(3.7,-1.18) node[midway,below] {$2a$};
\draw[<->] (.8,-.8)--(.8,1.1) node[midway,left] {$L$};
\fill (2.4,.15) circle (.055);
\node[below] at (2.4,.12) {$x$};
\node[above] at (2.5,1.92) {(b) Current loop};
\end{scope}
\end{tikzpicture}
\caption{Two finite-size magnetic models. (a) A charged body initially moves parallel to the boundary of the non-zero field region. The cross section shows the extent in the direction of field variation. (b) The longitudinal forces on the two transverse current segments sample different field strengths. The transverse contributions from the horizontal sides cancel. The illustrated force arrows are schematic.}\label{fig:geometry}
\end{figure}

For a loop carrying a prescribed current $I$, the magnetic force is obtained by integrating $I\,\dd\bm{\ell}\times\B$ around the loop. The forces on the two sides parallel to $\ex$ cancel. The sides parallel to $\ey$, however, sample the magnetic field at different positions and experience oppositely directed axial forces of generally different magnitudes (Fig.~\ref{fig:geometry}b).  Denoting the axial position of the center of the loop by $x$, their sum gives
\begin{align}
 F_a(x)&=IL[B_z(x+a)-B_z(x-a)] \label{eq:loop0}\\
 &=\frac{C}{3a}\left(|x+a|^{3/2}-|x-a|^{3/2}\right). \label{eq:loop}
\end{align}
The net torque vanishes in the aligned configuration, so the non-rotating axial motion is consistent with the rigid-body equations. More generally, since the magnetic field has continuous first derivatives, the integrated force and torque are locally Lipschitz in the position and orientation of the loop. The motion is therefore locally unique for every positive size. We retain the idealization of a prescribed current and neglect induction effects, internal degrees of freedom, and back-reaction.

Equation~\eqref{eq:loop0} admits a particularly instructive interpretation. Since $\mu_d=2aLI$, the finite-loop force can be written as
\begin{equation}
 F_a(x)=\frac{1}{2a}\int_{x-a}^{x+a}F_0(u)\,\dd u,
\end{equation}
where $F_0(x)=\mu_d B_z'(x)$ is the point-dipole force. The finite-loop force is thus precisely the spatial average of the corresponding point-dipole force over the interval $[x-a,x+a]$. The same observation applies to the electric dipole of Sec.~\ref{ssec:edipol}. Thus, although distributed charges and finite dipoles couple to the external field in physically different ways, their regularization mechanisms are mathematically closely related.

There is, however, an important difference: the electric point-dipole force is even and positive away from the origin, whereas the magnetic one is odd. Averaging over a symmetric interval around the origin therefore yields a non-zero force in the former case and zero in the latter (Fig.~\ref{fig:forces}a,b).

Differentiating Eq.~\eqref{eq:loop} at the origin gives
\begin{equation}
 F_a'(0)=\frac{C}{\sqrt{a}}.
\end{equation}
Thus, sufficiently close to the origin, the force is linear in the displacement, $F_a(x)\sim Cx/\sqrt{a}$, rather than proportional to its square root; compare also Fig.~\ref{fig:forces}a. The origin remains an unstable equilibrium, but a dipole initially at rest there must remain at rest. Equivalently, the effective potential energy, defined by $F_a(x)=-U_a'(x)$, now decreases quadratically with the displacement, $U_a(0)-U_a(x)\sim Cx^2/(2\sqrt{a})$, just as in the rigid-sphere model of Norton's dome.  Here, however, this behavior results from the spatial sampling of the magnetic field rather than from contact geometry.
  
\subsection{A moving distributed charge\label{ssec:moving}}

The point-charge magnetic example involves the field $\B(y)=-B_*\sqrt{y_+}\,\mathbf{e}_z$, where $y_+=\max(y,0)$. We replace the point charge with a rigid body of mass $m$ and total charge $q>0$. For mathematical convenience, we assume a uniform charge distribution in the $y$-direction over a width $2a$, as realized, for instance, by a uniformly charged rectangular block. As we shall see in Sec.~\ref{sec:general}, the restoration of uniqueness does not depend on this particular choice of geometry. To retain the rectilinear reference motion, we initially place the body so that it just touches the boundary of the non-zero field region (Fig.~\ref{fig:geometry}a). Let $d=y_{\rm cm}+a$ denote the transverse displacement from this reference position, and let $x$ denote the longitudinal coordinate of the center-of-mass.

The physical origin of the regularization is particularly simple. Upon a small displacement $d>0$, the fraction of the total charge exposed to the magnetic field increases linearly with $d$, while the field strength within the exposed region scales as $\sqrt d$. Assuming pure translation, the effective magnetic field is obtained by averaging over the charge distribution:
\begin{equation}
 g_a(d)=\frac{1}{2a}\int_{d-2a}^{d}\sqrt{y_+}\,\dd y
 =\frac{d_+^{3/2}-(d-2a)_+^{3/2}}{3a}.\label{eq:magcharged}
\end{equation}
The effective magnetic field is thus $\B_{\rm eff}(d)=-B_*g_a(d)\ez$. In particular, for $0<d<2a$, we have $g_a(d)=d^{3/2}/(3a)$, rather than the square-root dependence of the point-charge model. Figure~\ref{fig:forces}c illustrates this change in the onset of the effective magnetic field. The averaged field has a continuous first derivative, including at the boundary of the field region.

The translational equations are
\begin{equation}\label{eq:lorentzfinite}
 \ddot x=-\beta g_a(d)\dot d,\qquad \ddot d=\beta g_a(d)\dot x,\qquad \beta=qB_*/m.
\end{equation}
Since $g_a$ is locally Lipschitz, the reference solution $x=v_0t$, $d=0$ with initially vanishing transverse velocity is unique in these equations. As in the point-charge problem, the translational speed is constant.

It is instructive to compare the two distributed-charge examples. For the electric sphere of Sec.~\ref{ssec:unicharged}, the singularity of the field gradient lies initially inside the body, and spatial averaging produces a linear force to leading order. For the moving charge, however, the body initially only touches the region of non-zero field. The gradual penetration of the charge distribution into this region produces the $d^{3/2}$ dependence. The different power laws thus reflect the geometry of the charge distribution relative to the singularity rather than the distinction between electric and magnetic interactions.

Although magnetic torques can generally induce rotation of the block, both force and torque vanish along the rectilinear reference motion. The initially non-rotating body therefore admits this motion as a solution of the full rigid-body equations. Its uniqueness follows from the Lipschitz estimate~\eqref{eq:forcebound} developed in Sec.~\ref{sec:general} and its extension to magnetic forces and torques. No constraint enforcing pure translation is required. In the limit $a\to0$, the averaged field approaches the original field, and the non-unique point-charge model is recovered.

\section{When does finite size restore uniqueness?}\label{sec:general}

The preceding examples suggest two closely related ways in which finite spatial extent can restore uniqueness. For distributed charges, the crucial observation is that a singular field gradient need not produce a singular gradient of the total force. What matters is not the maximum value of the field gradient within the body, but its integral over the volume occupied by the charge distribution. In the magnetic example, for instance, the field gradient diverges as $y^{-1/2}$ at the boundary of the field region, but this singularity is integrable. The same holds for the singularity in the electric-charge example.

Consider a rigid body with a bounded volumetric charge density. Upon a small translation or rotation of the body, each charge element samples the field at a slightly different position. The resulting change in the total electric force can be bounded by
\begin{equation}
 |\Delta\F|\leq
 \rho_{\max}\bigl(|\Delta\mathbf r_{\rm cm}|+
 s_{\max}|\Delta\theta|\bigr)
 \int_K|\nabla\E|\,\dd^3r,\label{eq:forcebound}
\end{equation}
where $\rho_{\max}$ bounds the absolute value of the charge density, $\Delta\mathbf r_{\rm cm}$ is the displacement of the center-of-mass, $s_{\max}$ is the maximum distance of a charge element from the center, $\Delta\theta$ is the rotation angle, and $K$ is a fixed compact neighborhood containing the volumes swept out by the body for all nearby configurations under consideration. The estimate follows by integrating the change in the field along the displacement of each charge element. At singular points, it can be justified by first smoothing the field over a small spatial region and then taking the limit; the volume integral of the field gradient remains bounded for the fields considered here.

The same argument applies to the magnetic force and to the torques. The additional factors entering these expressions, namely the velocities of the charge elements and their moment arms, depend regularly on the rigid-body configuration and velocities. Thus, for the fields considered here, both force and torque are locally Lipschitz in the dynamical variables. With finite positive mass and nonsingular inertia, the rigid-body equations admit locally unique solutions, including the rotational degrees of freedom.
 
In the dipole examples, the argument is even simpler. Although the charges or currents are concentrated at points or along a curve, they couple directly to fields with continuous first derivatives. The finite-dipole forces are, therefore, locally Lipschitz without any requirement for a bounded volumetric charge density. It is the differentiation of the field in the point-dipole limit that destroys this property. Table~\ref{tab:summary} summarizes the finite-size modifications and their consequences for the motion in all five examples.

\begin{table}[htbp]
\centering\small
\begin{tabularx}{\textwidth}{@{}l >{\raggedright\arraybackslash}X >{\raggedright\arraybackslash}X >{\raggedright\arraybackslash}X@{}}
\toprule
System & Point-body behavior & Finite-size behavior near initial state & Unique finite-body motion\\
\midrule
Norton's dome & $h\propto r^{3/2}$ & $h_a\sim s^2/(2a)$ & Rest (sphere)\\
Electric charge
 & $F=qA\sqrt r$
 & $F\sim qA r_{\rm cm}/\sqrt a$
 & Rest (sphere)\\
Electric dipole & $F=(3Dp/2)\sqrt{|x|}$ & $F(0)=Dp\sqrt a$ & Accelerated departure\\
Moving charge
 & $g_0(d)=\sqrt{d_+}$
 & $g_a(d)=d_+^{3/2}/(3a)$ near $0$
 & Straight motion\\
Magnetic dipole & $F=C\sgn(x)\sqrt{|x|}$ & $F\sim Cx/\sqrt a$ & Rest (loop)\\
\bottomrule
\end{tabularx}
\caption{Finite-body modifications and their consequences for the specified initial data. Where forces are given, they refer to the radial or axial component relevant to departure. Here $r_{\rm cm}=|\mathbf r_{\rm cm}|$ and $d$ is the transverse displacement from the rectilinear reference motion.} \label{tab:summary}
\end{table}
The preceding results establish sufficient rather than necessary conditions for uniqueness. As Chen and Kuo's analysis already illustrates, these conditions need not be satisfied by every extended body. But can the restoration of determinism be reversed without changing the extended body itself, simply by modifying its environment? This possibility can be illustrated particularly simply by combining two of our magnetic examples.

Consider the rectangular current loop of Sec.~\ref{ssec:finloop}, but now place it in the magnetic field of Sec.~\ref{ssec:moving}, $\B(y)=-B_*\sqrt{y_+}\ez$. Orient the loop such that its sides of length $2a$ are parallel to the $y$-axis and its magnetic moment points in the negative $z$-direction. Initially, the loop is at rest, with one of its current segments of length $L$ just touching the boundary of the non-zero field region. Let $d=y_{\rm cm}+a$ denote the displacement of the loop from this initial position. The resulting force in the $y$-direction is
\begin{equation}
 F_a(d)=ILB_*\left[\sqrt{d_+}-\sqrt{(d-2a)_+}\right].
 \label{eq:loopcounterexample}
\end{equation}
The transverse forces cancel, and by symmetry, the net torque vanishes. For $0<d<2a$, the equation of motion thus reduces to
\begin{equation}
 M\ddot d=ILB_*\sqrt d.    
\end{equation}
We have recovered the normal form of Norton's dome for a body of finite spatial extent. The loop may remain at rest indefinitely or depart at an arbitrary later instant.

The contrast with the charged block of Sec.~\ref{ssec:moving} is instructive. As the block penetrates the field region, an increasing fraction of its charge is exposed to the magnetic field. In the case of the loop, however, an entire current segment enters the field region simultaneously. The additional factor of $d$ responsible for the regularization in the charged-block example is absent. Thus, the same magnetic field gives rise to deterministic and indeterministic motion for two different extended bodies. Conversely, the very same current loop, whose dynamics were regularized in Sec.~\ref{ssec:finloop}, exhibits indeterminism in a different external field.\footnote{Even a body of positive volume may retain the indeterminism of the moving point-charge model if its charge is confined to a plane parallel to the field boundary and its charge centroid coincides with its center-of-mass.}

This counterexample does not contradict our sufficient conditions for uniqueness: the current is confined to a curve, and the external field is not continuously differentiable. What matters is therefore not simply the spatial extent of the body, but the distribution of its charge or current in relation to the spatial variation of the external field.

Returning to Norton's dome, we may ask whether the geometrical regularization can similarly be reversed by modifying the environment of the extended body. One might be tempted to design a supporting surface whose signed radius of curvature approaches $-a$, thereby formally recovering a curvature singularity in the center-of-mass curve according to Eq.~\eqref{eq:radii}. However, \citet{ChenKuo2026} exploit a simple geometrical observation: the sphere cannot occupy a position in which its original point of contact lies in its interior. This restriction bounds the gravitational height loss by $|\Delta\mathbf r_{\rm cm}|^2/(2a)$, where $\Delta\mathbf r_{\rm cm}$ is the displacement of the center-of-mass from its initial position.   Under the assumed contact and energetic conditions, spontaneous departure from rest is therefore excluded, irrespective of the detailed shape of the supporting surface. In this respect, the geometrical regularization is more robust against changes in the environment than that of the finite magnetic dipole. In both cases, however, the restoration of determinism requires more specific conditions than the mere spatial extension of the moving body.


 \section{Delayed departure in the zero-size limit}
\label{sec:limit}

In all four electromagnetic examples, the original point-body force laws are recovered in the limit of vanishing spatial extent, with the charge or dipole moment held fixed. In this sense, the original Lipschitz indeterminism is recovered. But how do the non-unique trajectories of the point-body models relate to the unique trajectories of their finite-size counterparts?

Consider again the finite magnetic loop in the original magnetic field of Sec.~\ref{ssec:finloop}, holding its mass $M$ and magnetic moment $\mu_d$ fixed as its size tends to zero.  Unlike the point dipole, the finite loop cannot spontaneously depart from its unstable equilibrium. In accordance with our ordinary physical intuition, such a departure requires a perturbation of the initial state, however small. Could the delayed-departure solutions of the point dipole be understood as limiting cases of such perturbation-induced motion?

Close to the origin, the equation of motion of the finite loop is approximately that of an inverted harmonic oscillator,
\begin{equation}
 \ddot{x}\simeq\frac{C}{M\sqrt{a}}x
 =\frac{x}{\tau_a^2},
 \qquad
 \tau_a=\sqrt{\frac{M}{C}}\,a^{1/4}.
\end{equation}
Perturbations along the unstable direction thus grow exponentially on a characteristic timescale $\tau_a$ that tends to zero with the loop size. An analogous observation applies to the finite sphere on Norton's dome, where the corresponding timescale is $\sqrt{a/g}$, and the singular nature of this limit is already noted by \citet{ChenKuo2026}.

Two competing effects are therefore at work: the smaller the initial perturbation, the longer the body remains close to its equilibrium position; the smaller the body, the faster the perturbation grows. On the exponentially growing branch, the displacement behaves approximately as $x(t)\simeq\epsilon_a\exp(t/\tau_a)$. By choosing the initial displacement sufficiently small relative to the body size, we can arrange for the motion to reach the scale of the body size at any prescribed time $T$. We can make this argument precise.

Consider the outgoing branch of motion for which the kinetic energy equals the loss of effective potential energy relative to rest at the origin. Its speed is
\begin{equation}
 u_a(x)=\left(\frac{2}{M}\int_0^x F_a(s)\,\dd s\right)^{1/2},
 \qquad x>0,
 \label{eq:speed}
\end{equation}
with $F_a$ given by Eq.~\eqref{eq:loop}. For any prescribed delay $T>0$, choose the initial displacement $\epsilon_a$ such that
\begin{equation}
 \int_{\epsilon_a}^a\frac{\dd s}{u_a(s)}=T.
 \label{eq:delay}
\end{equation}
Such a choice always exists because $u_a(x)\sim x/\tau_a$ near the origin, so the travel time diverges logarithmically as the initial displacement tends to zero. We therefore consider the unique finite-loop solution with initial conditions $x_a(0)=\epsilon_a$ and $\dot{x}_a(0)=u_a(\epsilon_a)$.

The size dependence becomes particularly transparent by measuring distances in units of $a$. Equation~\eqref{eq:loop} implies that the speed can be written as $u_a(a\xi)=(a/\tau_a)v(\xi)$, where $v$ is independent of $a$ and satisfies $v(\xi)=\xi+O(\xi^3)$ near the origin. Equation~\eqref{eq:delay} then yields
\begin{equation}
 \log\frac{a}{\epsilon_a}=\frac{T}{\tau_a}+O(1)
 \qquad(a\to0).
\end{equation}
The exponentially small initial displacement anticipated above is thus confirmed. The initial velocity is bounded by $u_a(a)=(a/\tau_a)v(1)=O(a^{3/4})$. Both initial conditions therefore approach the original rest data in the point-body limit.

By construction, the loop remains within a distance $a$ of the origin until time $T$. After that instant, the arrival time at any fixed position $x>a$ is
\begin{equation}
 t_a(x)=T+\int_a^x\frac{\dd s}{u_a(s)}.
\end{equation}
As the size tends to zero, the speed approaches that of the point dipole, $u_0(x)=\sqrt{4C/(3M)}\,x^{3/4}$. Moreover, the dimensionless function $v(\xi)/\xi^{3/4}$ is continuous and positive for $\xi\geq1$ and approaches $\sqrt{4/3}$ at infinity. Consequently, $1/u_a(s)$ for $s\geq a$ is bounded by a size-independent multiple of $s^{-3/4}$. Since this is integrable at the origin, we obtain
\[
 t_a(x)\longrightarrow T+\int_0^x\frac{\dd s}{u_0(s)}.
\]
The limiting trajectory is therefore
\begin{equation}
 x_a(t)\longrightarrow
 \begin{cases}
  0, & 0\leq t\leq T,\\[4pt]
  \dfrac{C^2}{144M^2}(t-T)^4, & t>T.
 \end{cases}
 \label{eq:limit}
\end{equation}
This is precisely the delayed-departure solution of the point-dipole model. Immediate departure is recovered by choosing $\epsilon_a=a$, departure in the opposite direction by reflection, and permanent rest by choosing exact rest at every positive size.

The delayed-departure solutions of the point dipole thus admit a surprisingly ordinary physical interpretation: they can be obtained as limits of perturbation-induced departures from an unstable equilibrium. At finite size, the departure time is encoded in the initial conditions rather than generated spontaneously. In the zero-size limit, the perturbations vanish while their dynamical consequences survive.

Note that this result depends on taking a joint limit of body size and initial perturbation. Taking the size to zero while maintaining exact rest selects only the stationary solution. Nor does our construction establish that any particular physical perturbation realizes a prescribed waiting time. What it does establish is that every trajectory of the aligned point-like dipole model starting from exact rest at the origin has deterministic finite-size antecedents.

 \section{Discussion and conclusion}

The finite sphere on Norton's dome and the four finite electromagnetic bodies considered here exhibit a common pattern: non-uniqueness in a point-body description is absent in an appropriate description of the same interaction with an extended test body. Whereas the mechanical regularization modifies the geometry of the accessible configurations, the electromagnetic regularizations modify the effective force law. Although distributed charges and finite dipoles couple to the external field in physically different ways, their regularization mechanisms are mathematically closely related: in both cases, the effective force involves spatial averaging. The moving-charge example illustrates that the restoration of determinism is not restricted to the conversion of potential energy into kinetic energy, and the finite electric dipole illustrates that it need not entail the persistence of rest.

The comparison becomes particularly interesting when we investigate the robustness of these regularizations. The finite sphere is protected against spontaneous departure from rest by a geometrical restriction that is independent of the detailed shape of the supporting surface. The finite current loop enjoys no comparable protection against changes in the external field. Indeed, the same magnetic field that gives rise to unique motion of a suitably distributed charge admits non-unique motion of a suitably positioned current loop. Conversely, the same loop that exhibits deterministic motion in one magnetic field exhibits indeterminism in another. The restoration of determinism is thus not a property of the extended body alone but depends on the particular interaction between the body and its environment.

These observations bear on the dialectic between Wilson and Fletcher. The electrostatic and magnetostatic constructions weaken the suggestion that the descriptive gaps of the mechanics of perfect constraints are sufficient to account for the range of examples of Lipschitz indeterminism. The present investigation identifies a common idealization across these examples, whose removal can be consequential for determinism. However, filling a descriptive gap may remove indeterminism from a particular model without eliminating it from the resulting class of models. The point-body idealization can be responsible for the indeterminism of a particular construction without being indispensable for the construction of indeterministic systems.

Naturally, our extended bodies still involve idealizations. In particular, the current loop carries an idealized line current, and we have not established that the prescribed-field descriptions arise as limits of fully coupled microscopic models of matter and fields. Our sufficient conditions for uniqueness show, however, that the regularizing effect of bounded volumetric charge distributions extends beyond the particular field profiles investigated here. These are results about the relationship between classical effective descriptions, not claims about the ultimate constitution of matter.

The zero-size limit adds another dimension to this comparison. Our result does not challenge the diagnosis that the failure of determinism in the original magnetic-dipole model is an artifact of the point-body idealization. It does, however, qualify what follows from this diagnosis. Every delayed-departure solution can be recovered as a limit of deterministic finite-body motions with suitably chosen vanishing perturbations of the initial data. The trajectories themselves need not be artifacts of the idealization, even though their non-unique relation to the initial state is. In this example, the indeterminism of the idealized description reflects a singular increase in sensitivity to initial conditions in the corresponding family of deterministic models.

The significance of an idealization for determinism cannot be assessed independently of the physical interaction in which it is involved. Norton's dome and its electromagnetic counterparts may thus be particularly instructive as examples of how determinism can be lost, restored, and lost again in the passage between classical descriptions.  

\section*{Acknowledgments}
The investigation was conceived in response to the work of Chen and Kuo and developed from the author's earlier magnetostatic examples. Substantial assistance from ChatGPT (OpenAI, GPT-6.2) was used in exploring finite-size models, developing the mathematical arguments, preparing the illustrations, and drafting the manuscript. Responsibility for the final arguments and conclusions rests with the author.

\bibliographystyle{plainnat}
\bibliography{finite_size}

@article{Norton2003,
  author = {Norton, John D.},
  title = {Causation as Folk Science},
  journal = {Philosophers' Imprint},
  year = {2003}, volume = {3}, number = {4}, pages = {1--24}
}

@article{Norton2008,
  author = {Norton, John D.},
  title = {The Dome: An Unexpectedly Simple Failure of Determinism},
  journal = {Philosophy of Science}, year = {2008}, volume = {75}, pages = {786--798}, doi = {10.1086/594524}
}

@article{Malament2008,
  author = {Malament, David B.},
  title = {Norton's Slippery Slope},
  journal = {Philosophy of Science}, year = {2008}, volume = {75}, pages = {799--816}, doi = {10.1086/594525}
}

@article{Wilson2009,
  author = {Wilson, Mark},
  title = {Determinism and the Mystery of the Missing Physics},
  journal = {British Journal for the Philosophy of Science}, year = {2009}, volume = {60}, pages = {173--193}, doi = {10.1093/bjps/axn052}
}

@article{Fletcher2012,
  author = {Fletcher, Samuel C.},
  title = {What Counts as a {Newtonian} System? The View from {Norton}'s Dome},
  journal = {European Journal for Philosophy of Science}, year = {2012}, volume = {2}, pages = {275--297}, doi = {10.1007/s13194-011-0040-8}
}

@misc{ChenKuo2026,
  author = {Chen, Guan-Chuan and Kuo, En-Jui},
  title = {Finite Bodies on {Norton}'s Dome: Escape-Time Divergence and a Center-of-Mass Barrier Theorem},
  year = {2026}, note = {arXiv:2611.16797 [math-ph]}, url = {https://arxiv.org/abs/2611.16797}
}

@misc{Passon2026,
  author        = {Oliver Passon},
  title         = {Magnetostatics: A Surprisingly Simple Failure of Determinism},
  year          = {2026},
  eprint        = {2612.26314},
  archivePrefix = {arXiv},
  primaryClass  = {physics.hist-ph},
  note          = {arXiv:2612.26314},
  url           = {https://arxiv.org/abs/2612.26314}
}

@article{Fletcher2019,
  author  = {Fletcher, Samuel C.},
  title   = {Minimal Approximations and {Norton}'s Dome},
  journal = {Synthese},
  year    = {2019},
  volume  = {196},
  pages   = {1749--1760},
  doi     = {10.1007/s11229-018-1676-0}
}

@misc{Korolev2007b,
  author = {Korolev, Alexandre V.},
  title  = {The {Norton}-Type {Lipschitz}-Indeterministic Systems and Elastic Phenomena: Indeterminism as an Artefact of Infinite Idealizations},
  year   = {2007},
  note   = {PhilSci Archive preprint},
  url    = {https://philsci-archive.pitt.edu/4314/}
}

@article{Xia1992,
  author  = {Xia, Zhihong},
  title   = {The Existence of Noncollision Singularities
             in Newtonian Systems},
  journal = {Annals of Mathematics},
  volume  = {135},
  number  = {3},
  pages   = {411--468},
  year    = {1992},
  doi     = {10.2307/2946572}
}

@article{Laraudogoitia1996,
  author  = {P{\'e}rez Laraudogoitia, Jon},
  title   = {A Beautiful Supertask},
  journal = {Mind},
  volume  = {105},
  number  = {417},
  pages   = {81--83},
  year    = {1996},
  doi     = {10.1093/mind/105.417.81}
}

@article{VanStrien2014,
  author  = {van Strien, Marij},
  title   = {The {Norton} Dome and the Nineteenth
             Century Foundations of Determinism},
  journal = {Journal for General Philosophy of Science},
  volume  = {45},
  number  = {1},
  pages   = {167--185},
  year    = {2014},
  doi     = {10.1007/s10838-014-9241-0}
}
\end{document}